\documentclass{aa}  
\usepackage{graphicx}
\usepackage[varg]{txfonts}
\usepackage{natbib}

\usepackage[dvipsnames]{xcolor}
\usepackage{soul}

\newcommand\inred[1]{#1}
\newcommand\inredsout[1]{}

\usepackage{ulem}

\newcommand\U[1]{{\,\rm #1}}
\newcommand\E[1]{\times10^{#1}}
\newcommand\tht{\theta}
\newcommand\sg{\sigma}

\newcommand\rs[1]{_\mathrm{#1}}

\newcommand\sgpar{\sigma_\parallel}
\newcommand\sgperp{\sigma_\perp}

\begin{document}

\title{SN~1006: a supernova remnant with severe disorientation  problems.\\
Results from a detailed analysis of radio polarization data}

\titlerunning{Radio polarization of SN~1006}
\author{%
    R. Bandiera\inst{1}
    \and
    O. Petruk\inst{2,3}
}

\institute{%
    INAF - Osservatorio Astrofisico di Arcetri, Largo E. Fermi 5, 50125 Firenze, Italy\\
    \email{rino.bandiera@inaf.it}	
    \and
    INAF - Osservatorio Astronomico di Palermo, Piazza del Parlamento 1, 90134 Palermo, Italy
	\and
	Institute for Applied Problems in Mechanics and Mathematics, National Academy of Sciences of Ukraine, Naukova St. 3-b, 79060 Lviv, Ukraine
}

\date{Received ...; accepted ...}

\abstract{We present a detailed re-analysis of \inred{previously published} radio polarization data of the supernova remnant SN~1006, with the aim of \inred{identifying evidence for internal Faraday rotation and, consequently, constraining the structure of its magnetic field.} Using spatially dependent corrections for Faraday rotation, we construct polarization maps that provide a more accurate view of the projected magnetic field orientation than previously available. We find that the rotation measure \inred{within the area covered by the supernova remnant is typically greater than that of the surroundings, and exhibits} the same sign in both bright limbs \inred{which, if interpreted in terms of internal Faraday rotation,} rules out the two simplest geometrical interpretations of SN 1006 emission, namely, the polar-cap and barrel-like morphologies. Instead, we suggest a more complex configuration of the interstellar magnetic field, with both the large-scale field and its gradient nearly aligned with the line of sight, capable of reproducing the observed polarization, rotation measure, and surface brightness distributions. Furthermore, the observed polarization fraction (10–25\%) requires a prominent turbulent component of the magnetic field, comparable in strength to the ordered field and rather anisotropic. 
Our results demonstrate the importance of rotation measure mapping in reducing ambiguities in the magnetic field structure\inred{. More detailed radio observations as well as} more advanced 3D MHD models are needed to understand how ordered and (anisotropic) turbulent magnetic fields shape the radio polarization of young supernova remnants which exhibit predominantly radial magnetic polarization.}


\maketitle
\nolinenumbers

\section{Introduction}
\label{sec:intro}

It is observationally well known \cite[e.g.\ ][]{1976AuJPh..29..435D,2015A&ARv..23....3D} that young Supernova Remnants (SNRs) tend to exhibit a synchrotron radio polarization pattern consistent with a mainly radial magnetic field (MF); while in older SNRs the polarization pattern is compatible with a mainly tangential MF.

In the case of a mere compression at the SNR forward shock, predominantly tangential MFs (i.e.\ quasi-perpendicular to the shock normal) are expected in the shock downstream.
On the other hand, radial MFs (i.e.\ quasi-parallel to the shock direction) would require the activation of a mechanism that effectively enhances quasi-parallel fields.
While a "monopole-like" MF structure is theoretically untenable, one can imagine the coexistence of MF lines along the radial direction, but alternatively with both orientations.
Heuristically speaking, MF lines could be stretched as the result of some instability, but a physically based explanation of this effect would require very detailed and complex simulations (e.g.\ \citealt{1996ApJ...472..245J,1996ApJ...465..800J,2008ApJ...678..939Z}, but see also\ \citealt{2017ApJ...849L..22W}).
Unfortunately, this issue has not been fully assessed as yet.

Another observational issue is that regarding a sub-class of SNRs called barrel-shaped (or bilateral, or bipolar, or axisymmetric) SNRs.
The best two such examples are G296.5+10.0 (a.k.a.\ PKS 1209--51/52) and G327.6+14.6 (a.k.a.\ SN~1006). In the case of SN~1006, earlier analyses in radio \citep{1987A&A...183..118K,1988ApJ...332..940R} have shown a striking symmetry, with a symmetry axis running from SE to NW.
Only afterwards, by analyzing X-ray data, \citet{2004A&A...425..121R} have concluded that this SNR is not a barrel-shaped one, but its two brights limbs are more compatible with being two polar caps \cite[see also ][]{2008ApJ...680.1180C}.
Subsequent studies, either with an observational and a theoretical approach, have led to somewhat contradictory results \cite[e.g.\ ][]{2008ApJ...680.1180C, 2009MNRAS.393.1034P, 2010MNRAS.408..430S, 2011A&A...531A.129B}.

In particular, \citet{2009MNRAS.393.1034P} have found that the observed azimuthal variation of the radio surface brightness is compatible only with the barrel model of SN~1006 if the density and MF in the ambient medium are uniform. Instead, if there is a gradient of MF strength around this SNR (that is supported by slating limbs) then the contrast in brightness between different locations (in the non-thermal limbs, in the thermal SE portion of the shell and in the central region) points to the polar-caps morphology of SN~1006 \citep{2011A&A...531A.129B}.
At present, there is a fairly general consensus in interpreting those two bright limbs as polar caps, but the issue is not yet been confirmed.

Scope of the present work is to re-examine the radio data on SN~1006, published in \citet{2013AJ....145..104R}; \citet{2015MNRAS.449...88S}; \citet{2017MNRAS.466.4851V}.

The original data are from joined observations taken in 2003 with the Very Large Array and the Australia Telescope Compact Array at frequencies around 1.4~GHz, and are described in detail in \citet{2008ApJ...680.1180C} and \citet{2013AJ....145..104R}.
In the present paper, we explore the outcome from these observations,   namely,
a map in total intensity ($I$), two maps in the linear polarization Stokes parameters ($Q$ and $U$), plus a map of rotation measure (RM); all these maps cover the full area of SN~1006, with a pixel size of $2.5^{\prime\prime}$ and a resolution of $10^{\prime\prime}$. 

\section{Analysis of the rotation measure data}
\label{sec:rotation measure}

In order to correct for the Faraday rotation, \citet{2013AJ....145..104R} have used an average RM of $\sim12\U{rad\,m^{-2}}$ over the entire area of the SNR.
In the present work we aim instead at computing a position dependent \inred{RM}. 
This is intended to enable more accurate tracking of the emission polarization and\inred{, should these spatial variations be interpreted as a sign of internal Faraday rotation,} to better clarify the 3-D magnetic structure of SN~1006. \inredsout{For this reason we began with a detailed analysis of the available map of RM. }
The underlying idea is that\inred{, if the} measured RM may not be entirely due to the foreground medium, but it could be also affected by internal Faraday rotation, namely by propagation effects inside the remnant, which depend on the MF component along the LOS, \inred{it would} therefore contain also information on the MF structure inside the SNR. \inredsout{However, this analysis is motivated not only by the need to allow a more accurate correction of the polarization map, but also by the fact that, differently from the Stokes parameters, the net Faraday rotation along each LoS is only affected by the ordered MF component, while the overall effect of the component along the LoS of the random MF averages to zero. }\inred{Furthermore, if the overall MF structure is decomposed in a large-scale ordered MF component and a small-scale random MF, the average of which is zero, then, unlike the case for Stokes parameters, the total measured RM along each LoS would be sensitive exclusively to the ordered component.}

The available map does not cover uniformly the whole area, but only a small fraction of it (both inside and outside the SNR) with a highly fragmented pattern, where the polarized radio intensity of the SNR, or of background sources, or even of the Galactic diffuse medium, is sufficient to allow an estimate of the RM. \inred{It is worth noting that, in their analysis, \citet{2013AJ....145..104R} chose to exclude polarization data for which the polarized intensity (in individual pixels) was less than $2\,\sigma$, where $\sigma$ represents the noise level in the Stokes $Q$ and $U$ parameter maps.}
It is however quite reasonable that, in regions with very low surface brightness, the RM estimates are affected by a larger uncertainty, and that in addition even very low residuals of the original PSF sidelobes could affect the results.

\begin{figure} 
\centering
	\includegraphics[width=.47\textwidth]{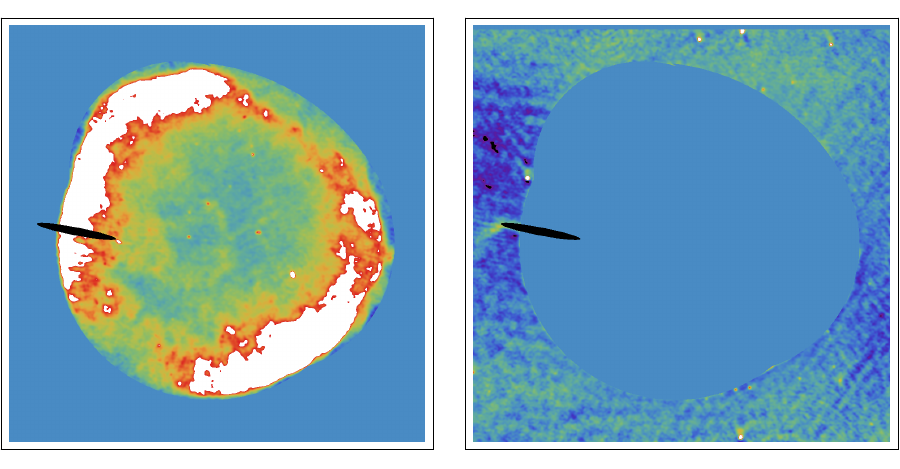}
        \caption{Extension of the ``inner'' region (left panel) and of the ``outer'' region (right panel). Within the two areas we show a very deep $I$ image, while a light blue colour fills the complementary area. It can be seen that the outer region is essentially free of SNR emission, while the fact that background level in the NE and SW sides is slightly lower than that in the NW and SE ones may be an instrumental effect. The black ellipse, visible in both panels, covers most of the emission from a background galaxy: unless explicitly mentioned, this area will be excluded in the following analysis.
        }
\label{fig:selectedfields}	
\end{figure}
\begin{figure} 
\centering
	\includegraphics[width=\columnwidth]{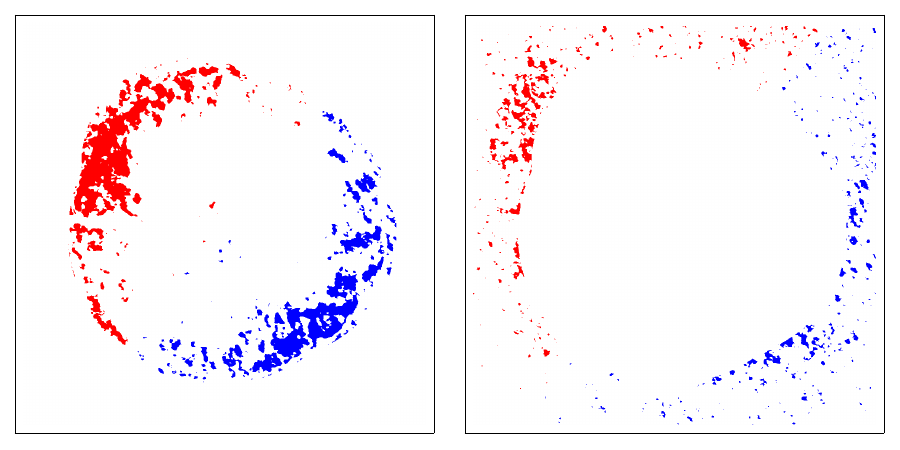}
        \caption{Pattern of the areas \inred{(in colour)} for which RM values are available, both in the inner region (left panel) and in the outer one (right panel). {  The red and blue colours outline respectively the NE and the SW sides. See text.}
        }
\label{fig:figinnerouterRMmasks}	
\end{figure}
As a preliminary step, we have defined a region that encloses the whole area covered by the SNR: in the following we will refer to it as the ``inner'' area; while the complementary region will be referred to as the ``outer'' area.
The extensions of the two regions are displayed in Fig.~\ref{fig:selectedfields} where, in addition, the area covered by a background galaxy is in black: this area will be excluded in the following analysis.
Fig.~\ref{fig:figinnerouterRMmasks} shows the areas for which measurements of the RM are available.
From this figure it is apparent how fragmented the spatial domain of these measurements is.

\begin{figure} 
\centering
	\includegraphics[trim=10 2 0 8,clip,width=\columnwidth]{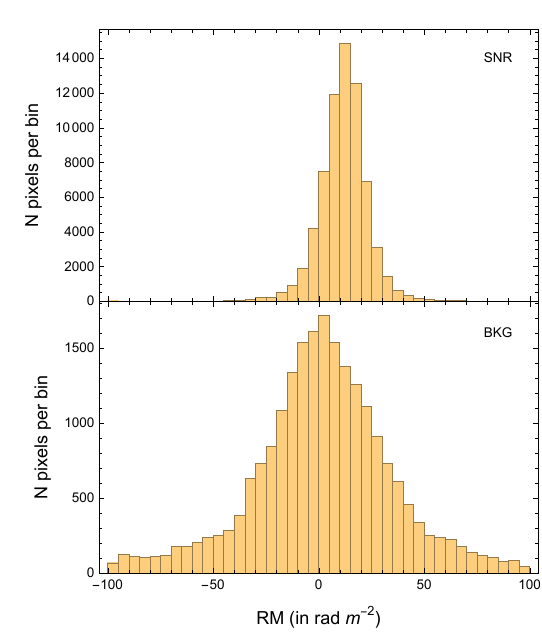}
        \caption{Histogram of the RM in the inner region (upper panel; SNR) in comparison with that in the outer region (lower panel; BKG). It clearly appears the RM values in the inner region have a standard deviation of $11.36\U{rad\,m^{-2}}$, and a positive average ($11.68\pm0.04\U{rad\,m^{-2}}$). The standard deviation of the (much noisier) background is $33.12\U{rad\,m^{-2}}$, while its average value is much smaller and less significant ($1.62\pm0.23\U{rad\,m^{-2}}$). The fact that the lower histogram shows a much larger width (by nearly a factor 3) is a likely effect of measurement errors, since in the outer pixels the surface brightness is very low.
        }
\label{fig:fighistogramRMsnrbkg}	
\end{figure}
\begin{table}
\caption{Statistical properties of RM (in $\U{rad\,m^{-2}}$) in the SN~1006 region 
from the VLA+ATCA data.}
\begin{tabular}{lcccc}
\hline\hline
Region & Number & Mean & Std.dev. &Std.dev. \\
  & of pixels & & &of the mean \\
\hline
SNR NE    & 32593 & 12.18  & 11.40  & 0.06 \\
SNR SW    & 31087 & 11.08  & 11.29  & 0.06 \\
SNR total & 67680 & 11.68  & 11.36  & 0.04 \\
BKG NE    & 12607 &  1.81  & 32.34  & 0.29 \\
BKG SW    & 8725  &  1.35  & 34.20  & 0.37 \\
BKG total & 21332 &  1.62  & 33.12  & 0.23 \\
\hline\hline
\end{tabular}
\tablefoot{`SNR' refers to values within the SNR boundary, `BKG' to the surrounding area (Fig.~\ref{fig:figinnerouterRMmasks}).
}
\label{tcb:table-RM-Reynoso-data}
\end{table}
\inredsout{Next, we have devised a method aimed at extracting the spatial information contained in these RM measurements. }In principle, correcting for the Faraday rotation would allow one to trace the real pattern of the MF structure; on the other hand, the usage of a very noisy RM map could have the opposite effect of  overshadowing and thus hiding the real polarization pattern.
\inred{However, some information regarding this issue can be inferred from the} global statistical properties of the RM in the inner and in the outer regions\inred{, which} are displayed \inred{in} the histograms in Fig.~\ref{fig:fighistogramRMsnrbkg} and summarized in Table~\ref{tcb:table-RM-Reynoso-data}.

In the upper panel of Fig.~\ref{fig:fighistogramRMsnrbkg}, related to the RM measurements in the inner area (67680 pixels), the histogram looks rather symmetric but slightly shifted towards positive values: the mean is $11.68\U{rad\,m^{-2}}$, the median $12.21\U{rad\,m^{-2}}$, and the standard deviation $11.36\U{rad\,m^{-2}}$.
Dividing this area into a NE side and a SW side, we have two subregions, outlined respectively in red and blue, in the upper panel of Fig.~\ref{fig:figinnerouterRMmasks}. We independently calculated the mean values on these two sides, obtaining $12.18\pm0.06\U{rad\,m^{-2}}$ and $11.08\pm0.06\U{rad\,m^{-2}}$, namely values very close, even if not identical, to those in \citet{2013AJ....145..104R} (respectively $12\U{rad\,m^{-2}}$ and $14.5\U{rad\,m^{-2}}$)\inred{. This small difference is likely due to some variation in the selection} of the areas.

In the lower panel of Fig.~\ref{fig:fighistogramRMsnrbkg}, for the RM measurements in the outer region (21332 pixels) the histogram is broader, and rather symmetric.
For this distribution one can compute a mean ($=1.62\U{rad\,m^{-2}}$) and a median ($=1.92\U{rad\,m^{-2}}$); while its standard deviation is $33.12\U{rad\,m^{-2}}$.
By approximating the distribution with a Gaussian, the (statistical) error on the mean can be reduced to $0.23\U{rad\,m^{-2}}$.

The RM measurements in the outer region, where the measured emission is very close to zero, are extremely noise-dominated. So, one may wonder whether their values can be averaged in the standard way, and to which extent one can believe in the error of the mean. Investigations in areas free of known sources have been actually performed, in which the RM is measured on the emission of extragalactic radio sources \citep{2022A&A...657A..43H}, or simply on the Galactic diffuse emission  \citep{2019A&A...623A..71V}. \citet{2022ApJ...940...75D} then showed good agreement between the two approaches, at least at intermediate latitudes ($10^\circ<|b|<50^\circ$).
In addition, \citet{2025ApJ...982..146P} showed how specially dedicated VLA observations can lead to better results on the Galactic RM than those from all-sky surveys, in which Galactic RM variations on scales smaller than $\sim1^\circ$ \inred{are not resolved}. Given all this, we believe that our analysis of the average RM outside the SNR gives reliable results.

In order to check also a possible unbalance between the outer area on the NE side and that on the SW side, we have split in two the whole outer area. The two subregions are outlined in the lower panel of Fig.~\ref{fig:figinnerouterRMmasks}, respectively in red and blue. We have calculated independently the average values on these two sides, obtaining respectively $1.81\pm0.29\U{rad\,m^{-2}}$ and $1.35\pm0.37\U{rad\,m^{-2}}$, so that the their difference is only $0.46\pm0.47\U{rad\,m^{-2}}$, i.e.\ not significant.

The fact that the measured RM on the SNR area is significantly different\inredsout{ from that in the surrounding areas}\inred{, 8--10 times higher, than that detected outside could} be easily explained if the former results from a combination of a foreground component and of an internal one. \inred{This hypothesis can be also} justified by an order-of-magnitude estimation. Since SN~1006 has a radius of $\simeq10\U{pc}$ and expands in a medium with density $\sim0.03$--$0.1\U{cm^{-3}}$ \cite[see e.g.][for a review on density estimates]{2019MNRAS.483.1537B}, a maximum RM $\sim 1\U{rad\,m^{-2}}$ can be reached in the case of a homogeneous MF of $\sim 3\U{\mu G}$. Therefore, in the presence of density and magnetic compression near the limb it is not surprising to find intrinsic RM strengths $\sim 10$--$100\U{rad\,m^{-2}}$, whose actual value depending on the MF structure.
\inred{Although none of these arguments is conclusive, we think that taken together they make this hypothesis plausible.}

In the following, in order to derive more accurately the pattern of the RM \inred{possibly} related to the SNR, \inred{in the following (starting from Fig.~\ref{fig:figRMinSNR24}) we will} subtract the mean value ($=1.62\U{rad\,m^{-2}}$) obtained above for the region outside the SNR area.
This is justified if most of the \inred{measured background RM originates} from the ambient medium in front of the SNR\inred{. This assumption is reasonable in the case under consideration, given that} this object has a rather large distance ($\sim 2\U{kpc}$) and a large Galactic latitude ($+14.6\degr$)\inred{, which implies that, when looking in that direction, any regions located behind the SNR lie at distances of more than $\sim 500\U{pc}$ from the Galactic plane.}
So that, instead of using the term ``background'', which we have used so far primarily for historical reasons, we should more properly have used the term “foreground RM".

\inred{After a comparison with the lower panel of Fig.~\ref{fig:figRMmaps0and24}, we} note \inred{however} that the effect of its subtraction is quite small, so that this refinement does not affect our overall results. In particular, since we have seen that the mean foreground RM values in the NE and SW sides are not significantly different, this correction does not cause any unbalance between the two sides\footnote{Very recent high quality results on SN~1006, obtained with the MeerKAT radio telescope, have been presented by \citet{2024ApJS..270...21C}. Even though the published data show only a RM map inside the SNR area, we had the chance (courtesy of W.~Cotton) to access \inred{all the data}, finding a qualitative agreement \inred{with what is} presented here. In particular, the RM mean values in the NE and SW sides exhibit the same sign, both for the region inside the SNR and for the region outside. Furthermore, in each case, the RM values on the NE and in the SW sides do not deviate by more than 30\% from their combined value.}.

\begin{figure} 
\centering
	\includegraphics[width=\columnwidth]{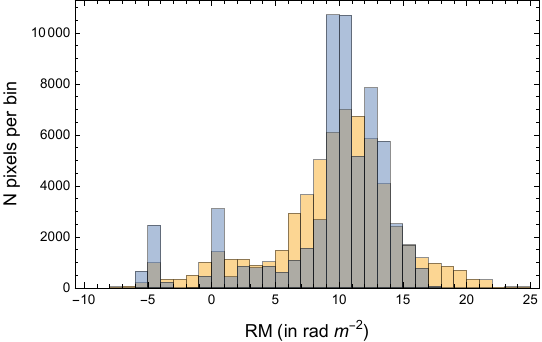}
        \caption{Histogram of the RM in the inner region, after a spatial convolution with Gaussian functions with standard deviations of, respectively, $0.5\U{arcmin}$ (orange histogram) and $1.5\U{arcmin}$ (blue histogram).
        Compared with the unconvolved case (upper panel in Fig.~\ref{fig:fighistogramRMsnrbkg}), now the standard deviation of the data displayed in the histogram is always smaller (respectively 5.16 and $3.18\U{rad\,m^{-2}}$); in addition, the structure of the histogram is getting more complex, with different features corresponding to different regions in the map.
        }
\label{fig:fighistogramsRM12and36}	
\end{figure}
\begin{figure} 
\centering
	\includegraphics[trim=0 5 0 30,clip,width=\columnwidth]{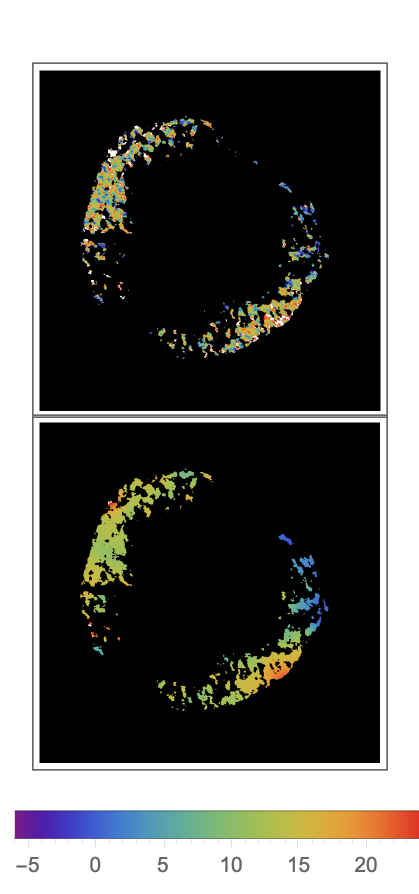}
        \caption{Comparison between the original RM map (upper panel), and its smoothed version (lower panel) after a convolution with a Gaussian kernel with $\sg=1\U{arcmin}$. In both frames the RM values range from $-6\U{rad\,m^{-2}}$ (blue color) to $+24\U{rad\,m^{-2}}$ (red color). White pixels, in the upper panel, are those whose values exceed the upper limit the plotted range. The smallest scale features, visible only in the upper map, are most likely due to noise; while the pattern still present in the bottom map is likely to be real.
        }
\label{fig:figRMmaps0and24}	
\end{figure}
\begin{figure} 
\centering
	\includegraphics[trim=0 0 0 0,clip,width=0.97\columnwidth]{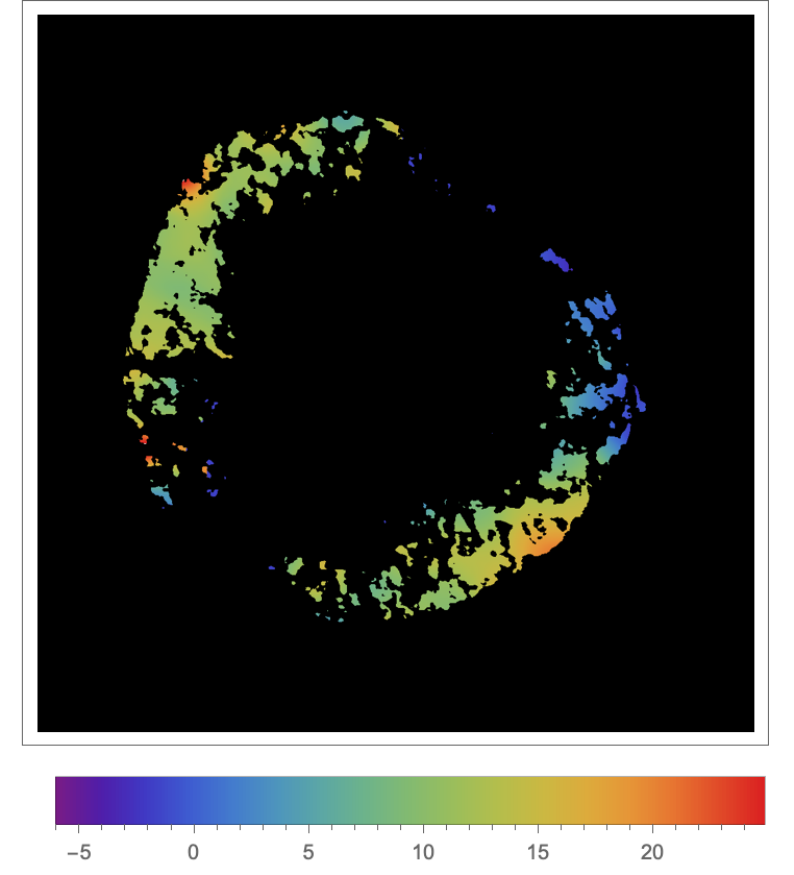}
        \caption{Map of the RM within the SNR area, convolved with a $\sg=1\U{arcmin}$ kernel, and also corrected for the mean value of the foreground RM. This is the RM map that will be used for correcting the polarization data for the Faraday rotation. The range is again between $-6\U{rad\,m^{-2}}$ to $+24\U{rad\,m^{-2}}$, so that one can appreciate the differences when compared to the lower panel of Fig.~\ref{fig:figRMmaps0and24}.
        }
\label{fig:figRMinSNR24}	
\end{figure}
As for the histogram of the RM from the inner region (upper panel in Fig.~\ref{fig:fighistogramRMsnrbkg}), also its spread is likely to suffer from measurement errors, as it may be argued by the fact that this histogram approximates rather well a Gaussian.
This can be verified by convolving the RM map with wider and wider Gaussian kernels, and see what is the effect on the distribution of values of RM. 

Given the highly fragmented domain over which the RM has been measured, we have applied a Gaussian convolution, limited to the pixels on which a RM value is available. To be more specific, for each pixel of the convolved map only the nearby pixels of the original map with a RM value known are summed together, with weights given by the (Gaussian) kernel matrix; the result is then divided by the sum of the weights, but again limited to those pixels with an RM measurement. While in principle this procedure allows one also to slightly extend the domain, we preferred to be conservative and limit our analysis to the domain of the RM measurements in the original image. 

Fig.~\ref{fig:fighistogramsRM12and36} shows the effects on the histograms, after convolutions with kernels with standard deviations of $0.5$ and $1.5\U{arcmin}$, respectively.
It may be also verified that, by convolving the RM map with Gaussian functions with increasing standard deviation, the standard deviation of the histogram decreases, and at the same time the histogram looks more structured (see Fig.~\ref{fig:fighistogramsRM12and36}).
\inred{This behaviour is also consistent with the hypothesis that physical variations in the RM are present within the area covered by the SNR.}
In the following we will adopt, as a reasonable compromise between high spatial resolution and low noise, a RM map obtained by convolving the original one with a Gaussian kernel with $\sg=1\U{arcmin}$.

A comparative look between the original RM map and that convolved with a Gaussian function with $\sg=1\U{arcmin}$ can be seen in Fig.~\ref{fig:figRMmaps0and24}, where the range of values is the same for both panels: from the comparison it is apparent how much the noise can be leveled out.
The convolved image after the subtraction of the foreground RM, is shown in Fig.~\ref{fig:figRMinSNR24}.

The structured histogram (as on Fig.~\ref{fig:fighistogramsRM12and36}), as well as the finding that different values of the RM correspond to different regions of the SNR clearly show that these differences in RM are not just a statistical effect, but reflect a real pattern of RM in the area covered by SN~1006\inredsout{, and likely due to internal Faraday rotation with a given magnetic structure}.

The pattern of the RM inside the area covered by the SNR, as shown in Fig.~\ref{fig:figRMinSNR24}, looks rather regular: the regions with higher, positive values of RM are located close to the central sections of both (NE and SW) bright limbs, while lower and even negative RM values are present in the NW and SE regions.

\begin{figure} 
\centering
	\includegraphics[width=.47\textwidth]{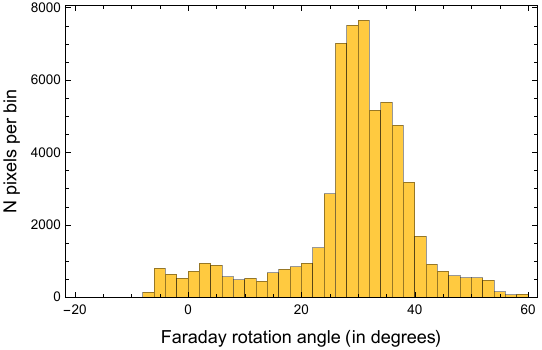}
        \caption{Histogram of the Faraday rotation angle (after correcting for the \rm{foreground} RM), in degrees, over the SNR area. This plot corresponds to data smoothed, like for obtaining Fig.~\ref{fig:figRMinSNR24}. The reference observation frequency is $1.38\E{9}\U{Hz}$. The mean value is $27.41\degr\pm0.04\degr$, with a standard deviation of $10.8\degr$.
        }
\label{fig:fighistoanglecorr}	
\end{figure}

\begin{figure} 
\centering
	\includegraphics[trim=0 0 0 0,clip,width=0.97\columnwidth]{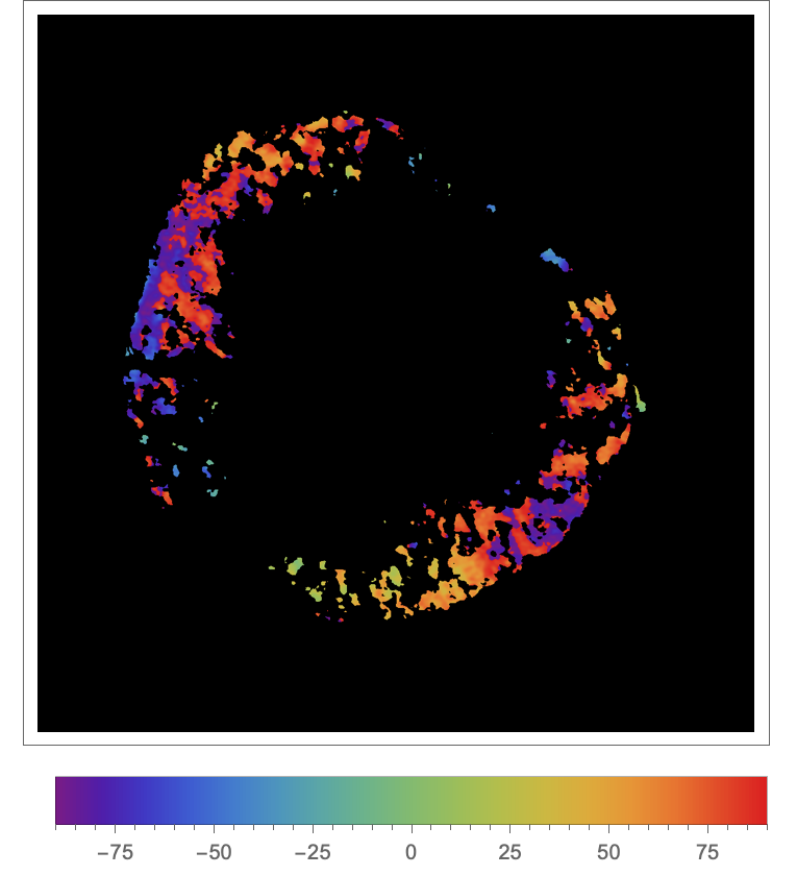}
        \caption{Map of the direction of the transverse MF (i.e.\ perpendicular to the LoS), uncorrected for Faraday rotation (in degrees, from the positive vertical axis anti-clockwise).
        }
\label{fig:figunderotpolangle}	
\end{figure}

\begin{figure} 
\centering
	\includegraphics[trim=0 0 0 0,clip,width=0.97\columnwidth]{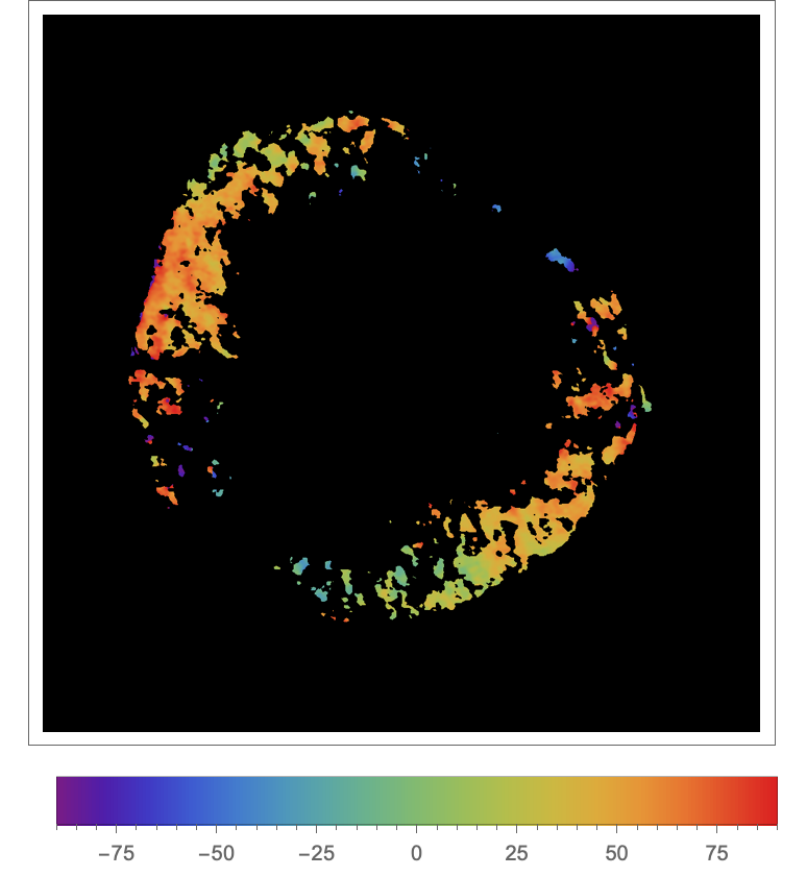}
        \caption{Map of the Faraday corrected (for both the foreground and internal RM) direction of the transverse MF, with the same angle conventions as in Fig.~\ref{fig:figunderotpolangle}.
        }
\label{fig:figderotpolangle}	
\end{figure}

\begin{figure} 
\centering
	\includegraphics[trim=0 0 0 0,clip,width=.97\columnwidth]{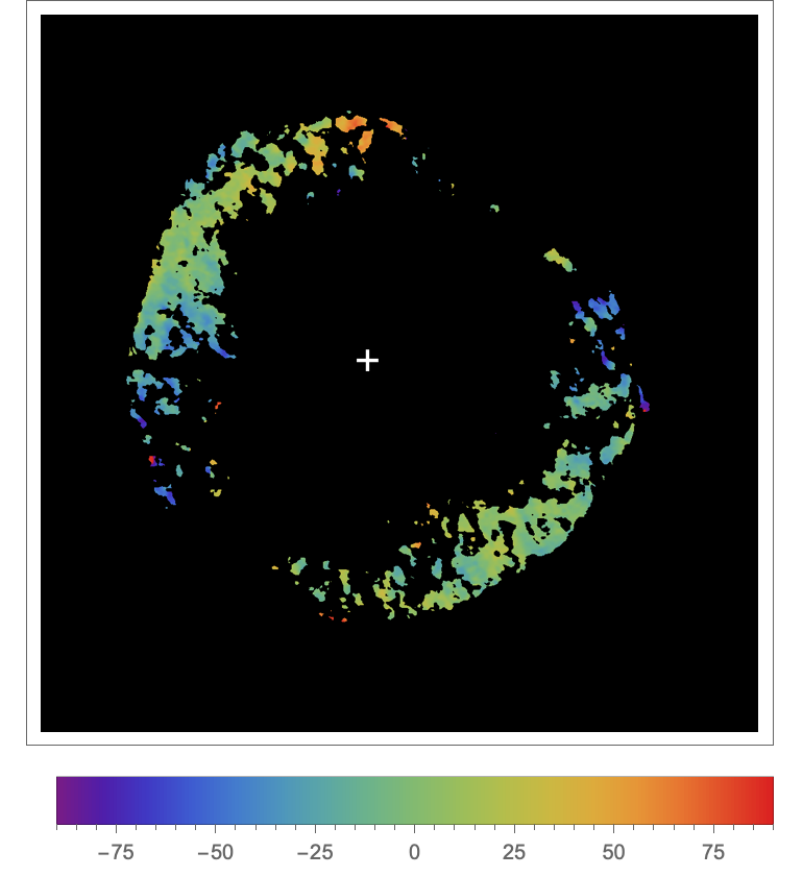}
        \caption{Map of the \inred{(corrected)} deviation angle (in degrees) between the $B$ direction and the radial orientation, where positive values correspond to anti-clockwise deviations. Here the SNR center (based on a circular fit of the X-ray limb along the SE side) is R.A.\,$15^{\rm h}2^{\rm m}56.9^{\rm s}$, {  Dec.\,$\!-41^\circ 55^\prime25^{\prime\prime}$;} anyway, the results depend only weakly on the exact choice of the SNR center. 
        A white cross marks this center.
        }
\label{fig:figangdevfromradial}	
\end{figure}

For all large-scale maps shown in this paper (from Fig.~\ref{fig:figRMmaps0and24} to Fig.~\ref{fig:figangdevfromradial}) we have used $1024\times1024$ maps, with $2.5''$ pixel size. They have the following boundaries: from $15^{\rm h}0^{\rm m}52.1^{\rm s}$ to $15^{\rm h}4^{\rm m}41.4^{\rm s}$ in Right Ascension, and from $-42^{\circ}17^{\prime}30^{\prime\prime}$ to $-41^{\circ}34^{\prime}52^{\prime\prime}$ in Declination.

\begin{figure} 
\centering
	\includegraphics[trim=0 0 0 3,clip,width=.97\columnwidth]{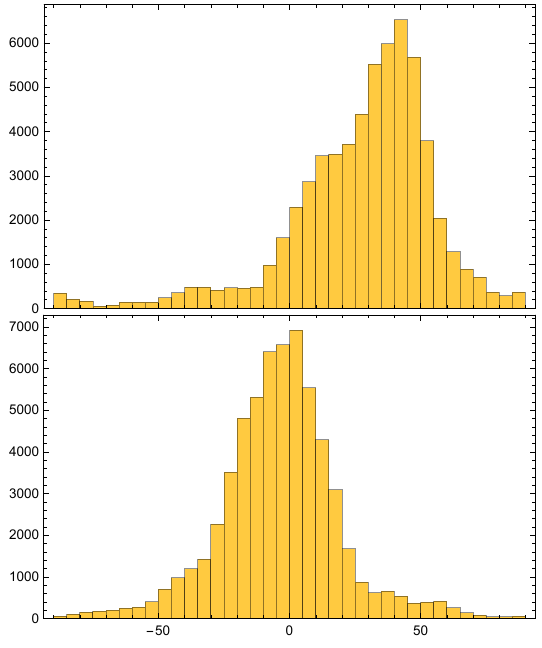}
        \caption{Upper panel: histogram of the estimated MF deviation from the radial direction (in degrees, before correcting for Faraday rotation). Lower panel: the same, but after that correction. It is apparent that in the latter not only the distribution is better centered around 0 degrees (i.e.\ the radial direction), but even more the distribution is much more symmetric. This shows the effectiveness of correcting the Faraday rotation point by point, instead of using a unique mean value for the RM.
        }
\label{fig:fighistbeforeandafter}	
\end{figure}
\begin{figure} 
\centering
	\includegraphics[width=.47\textwidth]{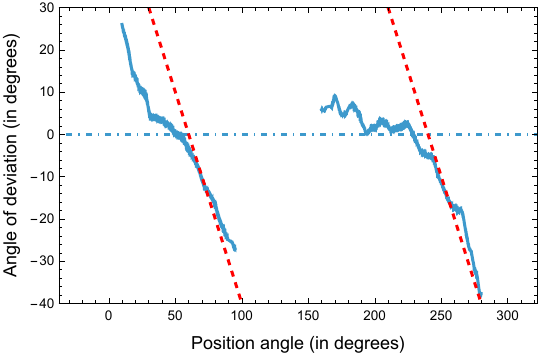}
        \caption{Azimuthal dependence of the angular deviation (same conventions as in Fig.~\ref{fig:figangdevfromradial}). For each pixel of the original map, on the x-axis we have plot the polar angle of its position, while in the y-axis the deviation angle from radial. In order to reduce the noise, a moving mean (over 30 points) has been applied. The two gaps, in the SE and the NW directions, appear because of the lack of measurements in those directions. It may be seen that near both bright limbs the deviation angle is close to zero, meaning a radial direction; while its derivative is negative, meaning a less pronounced divergence of the field lines, with respect to that of a pure radial pattern everywhere (represented by the horizontal blue dot-dashed line).
        On the other hand, a MF always parallel to the Galactic plane would give a significantly steeper pattern (red dotted lines).
        }
\label{fig:figazimuthalprofalpha}	
\end{figure}

\section{Polarization maps}
\label{sec:maps}
In their analysis, \citet{2013AJ....145..104R} have chosen to assume an uniform RM ($12\U{rad\,m^{-2}}$) to correct the radio polarization map for Faraday rotation.
Instead, for this correction, here we shall use the RM map described above\inredsout{, which is the sum of the foreground and the internal RM, after a Gaussian convolution with $\sg=1\U{arcmin}$} (as from Fig.~\ref{fig:figRMmaps0and24}, lower panel).

Indeed, the distribution of RM can be readily translated into a distribution of the angle corrections.
At the frequency of this radio observation ($1.38\U{GHz}$) the average value of these corrections is $27.41\degr\pm0.04\degr$, with a standard deviation of $10.8\degr$ in the distribution, and Fig.~\ref{fig:fighistoanglecorr} shows its distribution, from which the importance of a space-dependent Faraday correction becomes apparent, with rotations ranging from $\simeq-15\degr$ up to $\simeq+50\degr$.

Fig.~\ref{fig:figunderotpolangle} shows the (uncorrected) magnetic polarization map {  (the magnetic polarization being perpendicular to the standard, electrical one)}, while Fig.~\ref{fig:figderotpolangle} the derotated map. Note that \inred{for this derotation} the total RM has been considered. Given the high spatial fragmentation of the RM measurements, a more intuitive vector plot as displayed by \citet{2013AJ....145..104R} cannot be used here to accurately display the results: for this reason, we have preferred to use a colour code.

Since SN~1006, as other young SNRs, has a polarization pattern roughly consistent with a radial MF orientation, it is important to study the behaviour of the angle of deviation of the projected MF from the radial direction.
This directly provides information of how well the radial pattern is approximated, and if the deviations from it show any specific structure.
The map of this quantity is given in Fig.~\ref{fig:figangdevfromradial}.

{  Fig.~\ref{fig:fighistbeforeandafter} shows the distribution of estimated MF deviations from the radial direction, respectively before and after the correction for Faraday rotation. Note that in the latter case} the distribution is not only better centered around the radial direction, but also much more symmetric. We take this as a further evidence that the RM map as from \citet{2013AJ....145..104R} allows an effective spatially dependent correction of the Faraday correction.

One can further notice from Fig.~\ref{fig:figangdevfromradial} that, while in the bright limbs the deviation is small, which means that the mean direction of the field is almost radial, a rather regular scrolling, from positive to negative values, can be noticed in both quadrants (NE and SW) containing the two bright limbs.
This trend is even more clear in Fig.~\ref{fig:figazimuthalprofalpha}, where a moving average has been used, for both quadrants, in order to filter against noise.
{  For comparison, the red dotted lines show the behavior if, at the SNR limb, the MF remains parallel to the Galactic equator. In both bright limbs, the MF orientation pattern is then intermediate between being strictly radial internally and strictly parallel to the Galactic equator.}

\begin{figure*} 
\centering
	\includegraphics[width=.38\textwidth]{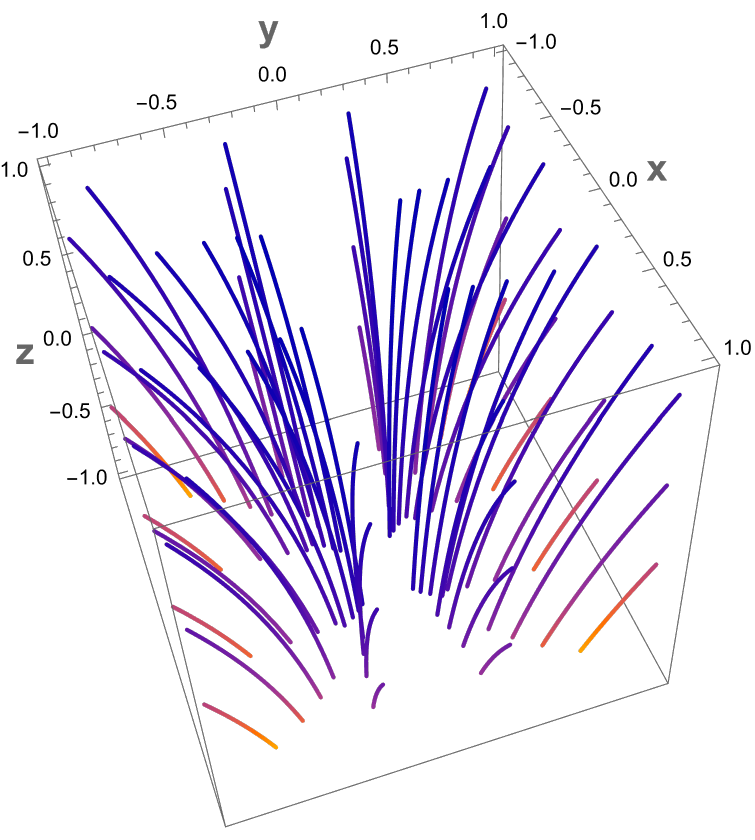}\hspace{1.3cm}\ 
    \includegraphics[width=.41\textwidth]{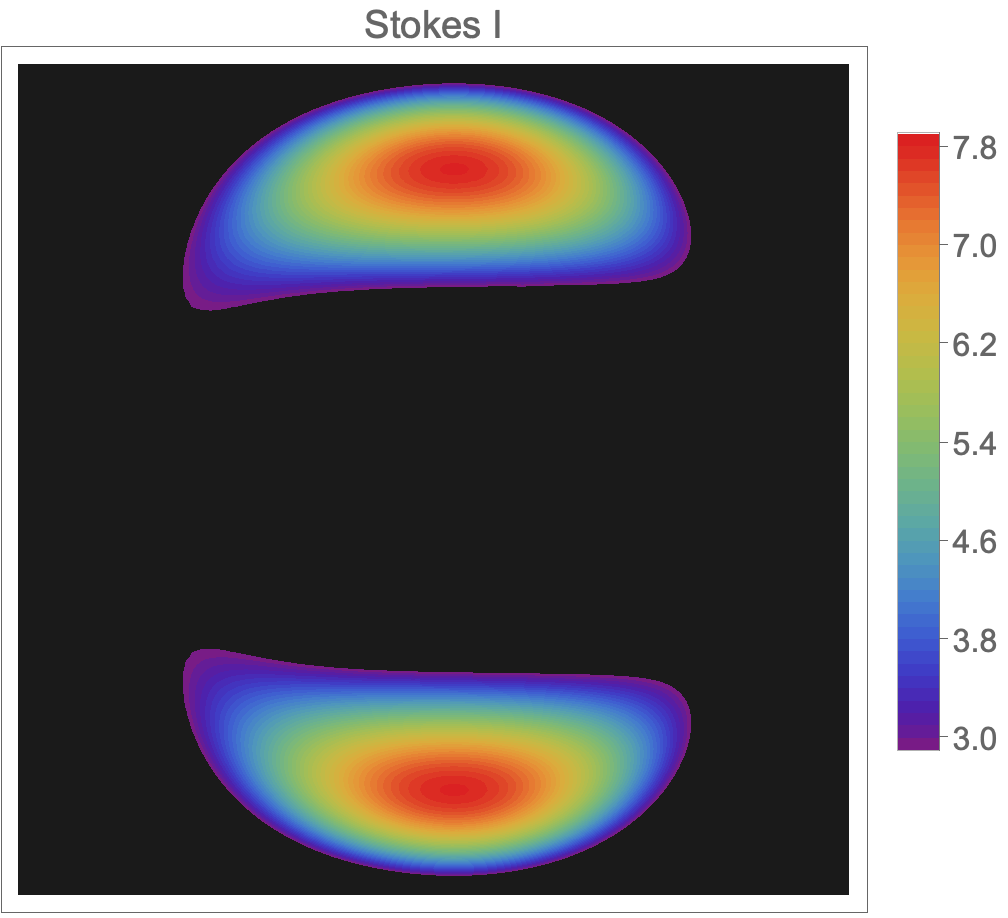}\\ 
    \includegraphics[width=.42\textwidth]{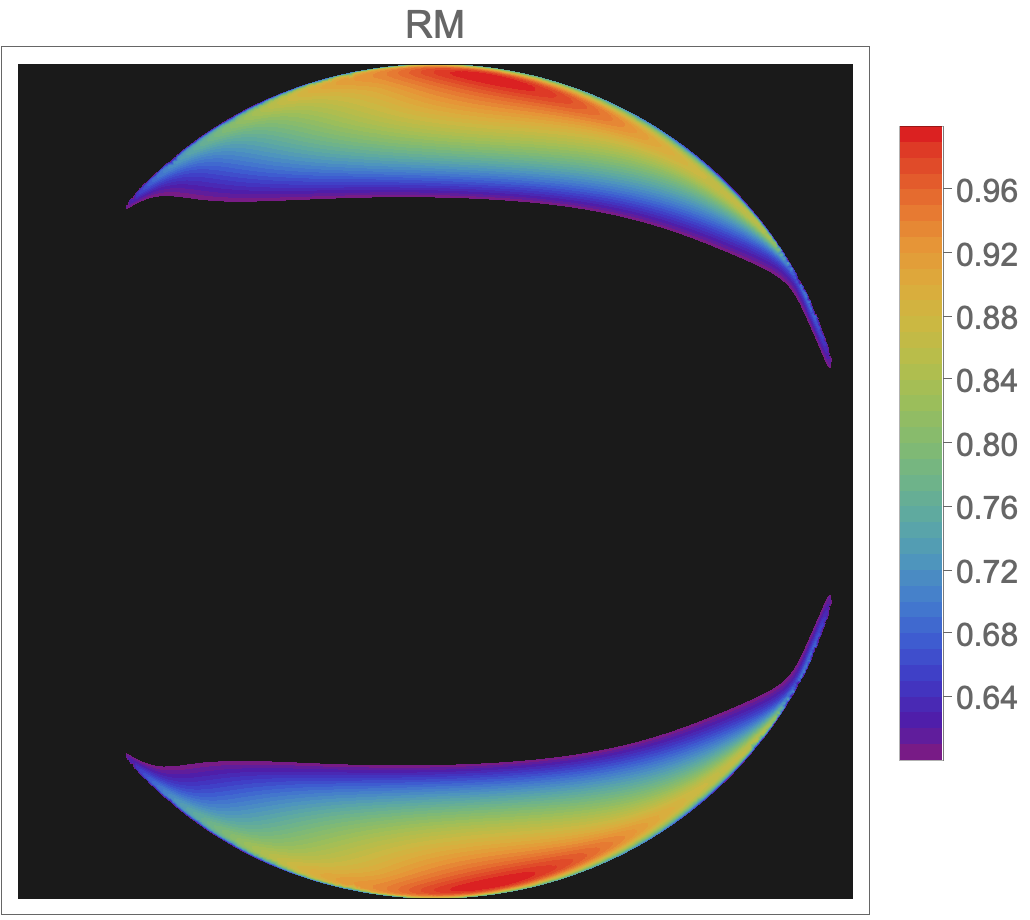}\ \hspace{7mm} 
	\includegraphics[width=.42\textwidth]{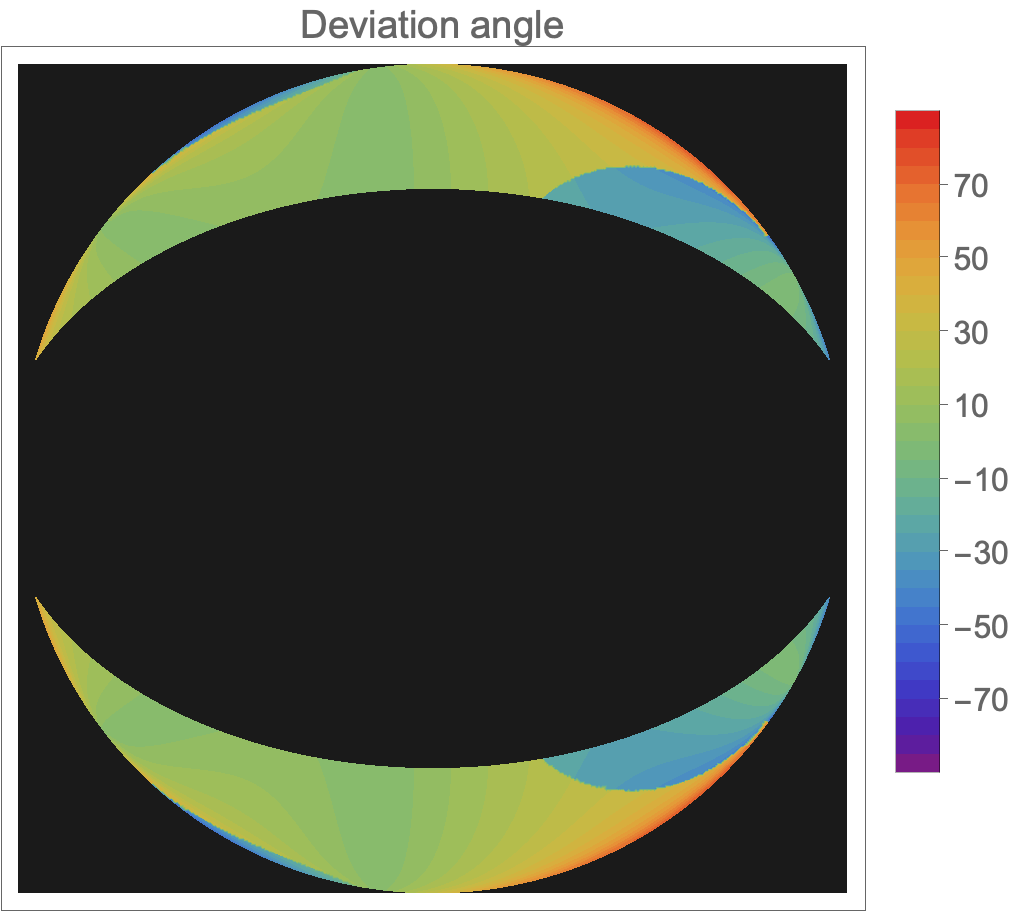}
        \caption{Ambient MF configuration as from Eq.~(\ref{eq:3DmodelMF}) with 
        $\xi=0.7$, $h=0.5$ ({\it top left}). LoS is parallel to $z$-axis.
        The image of the Stokes parameter $I$ is in arbitrary units ({\it top right}), RM in units of RM$\rs{max}$ ({\it bottom left}), the deviation angle of MF in degrees ({\it bottom right}) for a remnant of a supernova exploded in a uniform ISM with such interstellar MF. The $x$-axis is horizontal on these plots. The whole MF structure is inclined on $-5\degr$ from LoS to resemble the slightly convergent limbs in SN~1006, with NW to the right on our images. Deviation angle is in degrees with the same convention about the sign as on Fig.~\ref{fig:figangdevfromradial}. A mask is applied to the last image to simulate the limbs. 
        }
\label{fig:3Dmodelfig3DMF}	
\end{figure*}

\section{A possible ambient field configuration}
\label{sec:3DMFmodel}
An important property \inred{emerges} from Fig.~\ref{fig:figRMinSNR24}: the RM is positive \inred{at} both bright limbs of the SNR\inred{. Under the assumption that this effect is due to internal Faraday rotation, this suggests} that the mean component of the MF along the LoS has the same orientation on both rims. This could be naturally explained by a tilted barrel-like field geometry, while it would be more difficult to explain it in the framework of a polar-caps model. On the other hand, an inclined barrel-like geometry would imply a quasi-perpendicular orientation of MF directions in the limbs, whereas observations suggest a quasi-parallel shock to be there. A quasi-uniform ambient MF, running along the NE-SW direction, could rather naturally lead to a polar-caps structure, with MF directions that are close to the radial. 
However, the signs of the RM in the two bright limbs are opposite in this scenario.

Thus, in order to find a comprehensive explanation of the various properties, one should look for a more complex MF geometry, such as to provide (i) two bright NE and SW limbs and two weak SE and NW rims, (ii) nearly radial orientation of the MF in the limbs and (iii) similar MF structures along the LoS on both sides. 

For this, let us propose a geometry where 
the ambient MF and its gradient are nearly aligned with the LoS, with $\mathrm{grad}\,B$ directed away from the observer, in such a way that MF lines are divergent-like in the near half-sphere. The addition of some asymmetry between the NE-SW and NW-SE directions results in a MF configuration which is able to provide the main features of the observed maps. We may suggest as an example the following mathematical expression:
\begin{equation}
 \vec B=\exp\left(-\frac{z}{h}\right)
   \left[\frac{1-\xi}{3h}x^3 \hat e_x
   +\frac{\xi}{3h}y^3 \hat e_y
   +[(1-\xi)x^2+\xi y^2]\hat e_z\right],
 \label{eq:3DmodelMF}
\end{equation}
where $\hat e_i$ are the unit vectors for each axis, $h$ the length scale for the gradient, $\xi$ introduces asymmetry between $x$ and $y$ axes. This formula satisfies $\mathrm{div}\vec B=0$.
Fig.~\ref{fig:3Dmodelfig3DMF} shows lines of ambient MF as well as the maps of the Stokes parameter $I$, RM and deviation angle of MF polarization planes from the radial directions in an SNR evolving in such MF configuration.

The maps are derived by assuming a compression factor $=4$ at the unmodified shock and by following the prescription by \citet[][Sect.~3]{2016MNRAS.459..178B} for a shell-like SNR with a very low ratio of the strengths of the random to the ordered MF components \inred{$\sgpar/B_0$}.
{  Briefly, our model uses a thin-layer approximation to treat the SNR layer and, in addition, both the MF and the electron density are assumed to be constant across the layer. The observed polarization and RM maps are then derived by explicitly integrating along the line of sight, which, under the above assumptions, can be performed analytically. This model, although rather simple, reproduces the maps of observables well
(cf. images in \citet{2016MNRAS.459..178B} derived with the present receipt and in \citet{2017MNRAS.470.1156P} obtained with a more detailed approach).

A} detailed modeling of SN~1006, which requires 3D MHD simulations and parameter exploration, is beyond the scope of this paper. 
However, by comparing these plots from a toy model to observations presented in the previous sections we see that such ambient MF configuration could explain the main features of the radio emission from SN~1006. Namely, image of the total intensity is bilateral. The structure of RM map is similar to that on Fig.~\ref{fig:figRMinSNR24}. The distribution of deviation angles of the magnetic polarization planes is alike Fig.~\ref{fig:figangdevfromradial}. 
It is noticeable that the slight shift of maxima in RM (which is sensitive to component of MF along LoS) is in the opposite direction to the shift of maxima in the surface brightness (which is sensitive to component of MF transverse to the LoS). 

\section{Disordered component of magnetic field}
\label{sec:parameterized}

The SNR images on Fig.~\ref{fig:3Dmodelfig3DMF} are produced assuming an ordered MF only; while a random MF component could change the patterns if its anisotropy is very large and it dominates in strength over the ordered one.

In this paper we will mainly estimate the level of the random MF in SN~1006 by considering the polarization fraction, while a thorough analysis of its effects on the polarization pattern is postponed to a future work.
The distribution of the polarization fraction $\Pi$ over SN~1006 is shown on Fig.~4 in \citet{2013AJ....145..104R}.  Typical values of $\Pi$ are in the range $10\%\div 25\%$. As a comparison, the maximum polarization fraction that could happen in a uniform plasma with completely ordered MF is $69\%$; and the values of $\Pi$ in the model from the previous section (which neglects the random MF) are between $39\%$ and $69\%$, where levels lower than the theoretical maximum are due to variations of the direction of the MF along the LoS. 

It is obvious that one should add a random MF component to the model in order to lower the polarization fraction down to the observed values. Also note that the addition of a random component does not affect the polarization patterns if it is isotropic. 
Indeed, by considering an ordered MF with strength $B_0$ and an isotropic random component with $\sg=B_0$, the polarization fraction over the SNR becomes $\Pi=9.5\%\div21\%$ in our model. 
We may conclude that in the case of an isotropic random MF its strength in SN~1006 must be similar to that of the ordered component; while a stronger random MF should necessarily be anisotropic.

What could be the level of anisotropy in the random MF? \citet{2016MNRAS.459..178B,2024A&A...689A.137B} have analyzed properties of polarization in the presence of an anisotropic random component in the limit of a negligible level of $B_0$. In the present section we generalize that analysis to an intermediate ratio between the strengths of disordered and ordered MFs.

Let us assume the presence of a uniform {  mean} MF, $\vec B_0$, characterized by its intensity and orientation, and let us add to it a random MF, $\delta \vec B$, whose components follow Gaussian probability distributions, with zero mean.
Since the MF component along the LoS does not contribute to the observed synchrotron radiation, without loss of generality both $\vec B_0$ and $\delta \vec B$ can be assumed to lie on the plane fo the sky.
We parameterize an anisotropy for this random field by allowing the standard deviation of one field component, which we physically associate to the direction parallel to the motion of a local SNR shock wave, to be different from those along the other two directions, perpendicular to the shock motion.

By assuming the local shock front to be plane parallel, in the general case the geometric orientation of $\vec B_0$ with respect to the shock front requires two angles to be specified, while a third angle is needed to fix the tilt of the shock front with respect to the observer.
In the following we shall limit our analysis to the case in which the shock front is seen edge-on. This, combined with the former assumption of transverse MFs, simplifies the geometry considerably, in which case the angle $\tht$ between the ordered MF $\vec B_0$ and the direction of the shock normal is sufficient to describe the system.
In addition to this geometric parameter, all the physics of the turbulence, assumed to be Gaussian, can be summarized into two parameters: $\sgpar/B_0$, which represents the level of amplification of the turbulent parallel field with respect to the {  mean} field; and $\sgperp/\sgpar$, giving the ratio between the perpendicular and parallel turbulence.

As shown by \citet{2016MNRAS.459..178B,2024A&A...689A.137B}, the average Stokes parameter $\langle{\cal I}\rangle$ in a point along a LoS is calculated as
\begin{equation}
	\langle{\cal I}\rangle
	= \int {\cal I}\,{\cal P}(B_\|,B_\perp) dB_\|dB_\perp,
\label{xpol:IxPBB}
\end{equation}
where here the indices $\|$ and $\perp$ refer to the directions parallel and perpendicular to the shock normal.
A similar, but slightly more complex formula applies also for the Stokes parameter $\langle{\cal Q}\rangle$, in the direction parallel to $\vec B_0$ \citep[see Eqs.~20 and 21 in][]{2016MNRAS.459..178B}.
With this local orientation of the axes it also turns out ${\cal U}=0$, and the polarization fraction is then $\Pi\rs{x}=\langle{\cal Q}\rangle/\langle{\cal I}\rangle$.

The Gaussian probability function ${\cal P}$ for the fluctuations of the total MF component in the plane of the sky can be explicitly described by
\begin{equation}
 {\cal P}\!=\!\frac{1}{2\pi\sgpar\sgperp}
 \exp\!\left(\!-\frac{(B_\perp\!-\!B_0\sin\tht)^2}{2\sgperp^2}\!-\!\frac{(B_\|\!-\!B_0\cos\tht)^2}{2\sgpar^2}\!\right)
\label{xpol:PBBoblique} 
\end{equation}
where $B_0\cos\tht$ and $B_0\sin\tht$ are the components of the ordered MF, respectively parallel and perpendicular to the shock direction.
If $\sgpar=\sgperp\equiv\sg$, we have an isotropic (in the plane of the sky) random MF.
In agreement with the approach of \citet{2016MNRAS.459..178B,2024A&A...689A.137B}, we are not considering here correlations between polarization in different locations, and then we do not need to make any assumption on the power spectrum of the turbulence.

\begin{figure} 
\centering
	\includegraphics[trim=4 2 2 11,clip,width=\columnwidth]{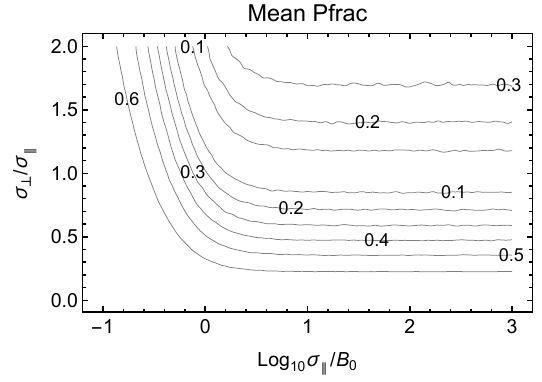}
        \caption{
        Dependence of the polarization fraction on the level of magnetic turbulence, as well as on the ratio of magnetic turbulence perpendicular and parallel to the shock velocity. This plot corresponds to the case in which the {  mean} field is parallel to the shock direction ($\tht=0$). Note that, for a dominant turbulence component ($\sgpar\gg B_0$), the polarization fraction vanishes for $\sgperp/\sgpar$ approaching 1. The plot is calculated for the electrons with index $s=2$; the maximum polarization fraction is $0.69$ for this case.
        }
\label{fig:dsp00Pfrac}	
\end{figure}
\begin{figure} 
\centering
	\includegraphics[trim=4 2 2 11,clip,width=\columnwidth]{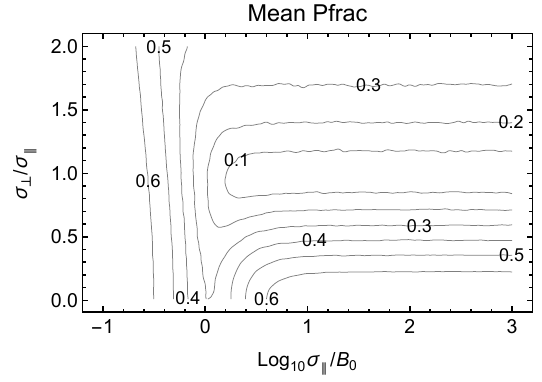}
        \caption{
        Same as Fig.~\ref{fig:dsp00Pfrac}, but now with a downstream {  mean} field strongly misaligned from the shock direction ($\tht=60\degr$).
        }
\label{fig:dsp60Pfrac}	
\end{figure}
In the absence of partial depolarization due to different layers along the same LoS and/or due to differential Faraday rotation along the LoS, any depolarization with respect to the maximum allowed limit (which is $(s+1)/(s+7/3)$, where $s$ is the power-law index of the particle energy distribution) would depend on the level of turbulence; and an asymptotic value of the polarization, in the case of a very large turbulence ($\sgpar\gg B_0$), will only depend on the value of the $\sgperp/\sgpar$ ratio.
Also, in the presence of a {  mean} field misaligned to the shock direction, the effect of turbulence will be that of changing the mean measured value of the angle of deviation from the radial direction; and in particular to lower it if $\sgperp/\sgpar<1$, then providing a radio polarization pattern more consistent with a mostly radial MF.

\citet{2016MNRAS.459..178B,2024A&A...689A.137B}
have derived analytic formulae for the synchrotron polarization in the presence of a random MF component, in two special cases: either the composition of an ordered MF plus an isotropic random MF, or an anisotropic random MF, but with a negligible ordered component. The more general case, of the composition of an ordered MF plus an anisotropic random MF, unfortunately does not allow any analytic solution.

In order to investigate this more general case, here we have used a numerical approach. We have substituted the integrals for the Stokes parameters, as from Eqs.\ 20 and 21 in \citet{2016MNRAS.459..178B}, with the composition of a large number of MF actualizations, according to the probability distribution as from Eq.~\ref{xpol:PBBoblique}. Each actualization consists of a fully ordered combined MF, but in each case with a different magnitude and direction. In each case we computed the $I$, $Q$ and $U$ Stokes parameters, and finally we summed them all up. For each figure a matrix of $400\times200$ elements has been produced, and 1000 actualizations have been combined for each element (the smoothness of the contours depends on the number of actualizations). Figs.~\ref{fig:dsp00Pfrac} and \ref{fig:dsp60Pfrac} display the resulting polarization fraction for some specific choices of the direction of the ordered MF.

The analytic solutions refer to specific locations in these plots. Cases with an ordered MF plus isotropic turbulence are located along the horizontal line defined by $\sgperp=\sgpar$; while those with anisotropic turbulence and no ordered MF correspond to the rightmost side of the two plots.

Let us first consider the case of $\vec B_0$ aligned with the shock velocity (i.e. $\tht=0$) and a standard slope ($s=2$) for particles accelerated in a strong shock.
Fig.~\ref{fig:dsp00Pfrac} gives the value of the polarization fraction, for a range of values of $\sgpar/B_0$ and $\sgperp/\sgpar$. 
One may see a behavior similar to what qualitatively expected: for $\sgpar\ll B_0$ the polarization fraction approaches the theoretical limit for any ratio between $\sgpar$ and $\sgperp$; if $\sgpar\gg B_0$, instead, it approaches an asymptotic limit, which is zero for $\sgperp=\sgpar$, while getting larger when the difference between $\sgperp$ and $\sgpar$ increases.
One should notice, though, that for $\sgperp<\sgpar$ this asymptotic polarization is consistent with a MF parallel to the shock direction, while for $\sgperp>\sgpar$ it is consistent with an orthogonal field.

The effect in the case of a {  mean} field that is misaligned with the shock direction is shown in Fig.~\ref{fig:dsp60Pfrac} (here for a specific misalignment angle of $60\degr$). 
The level of anisotropy is undetermined for $\sgpar/B_0\lesssim 1$ in an oblique shock. Instead, the anisotropy derived from the value of $\Pi$ is independent of $\sgpar/B_0$ if the turbulent MF is dominant.

These properties may be used to put limitations on the level of anisotropy in the random component of MF in SN~1006 by considering the observed polarization fraction. In particular, we may consider Fig.~\ref{fig:dsp00Pfrac} for a quasi-radial MF in SN~1006 and observed values $\Pi=0.10\div 0.25$. In case the random MF is isotropic ($\sgpar=\sgperp$), its ratio to the ordered component is compatible with \inred{$\sgpar/B_0\approx 1.0\div1.4$}. If, instead, the disordered MF is anisotropic then there are two alternatives:   
(a) $\sgpar/B_0\gtrsim 1.4$, then either $\sgperp/\sgpar$ or $\sgpar/\sgperp$ could be in the range $1.3\div1.5$ or (b) \inred{$\sgpar/B_0\lesssim 1$}, then the ratio of the perpendicular to the parallel turbulent field $\sgperp/\sgpar$ may be quite high. 

\section{CONCLUSIONS}
\label{sec:conclusions}
We have performed a detailed analysis of the radio polarization data on the remnant of supernova SN~1006. In particular, we focus on the rotation of the polarization planes inside and outside of SNR. We have shown that, in order to reveal the true orientation of \inred{the tangential} MF, it is important to apply the spatially resolved correction for the Faraday rotation in SN~1006 (Fig.~\ref{fig:fighistbeforeandafter}). The pixel-by-pixel Faraday correction is applied to analysis of other SNRs, e.g. of Puppis~A \citep{2018MNRAS.477.2087R}.
\inred{About the potential detection of an internal Faraday rotation effect, our results are not, in themselves, conclusive, and they highlight the need of better radio data.}

Beyond the specific case of SN~1006, a more general goal of this manuscript is to show that, if the intrinsic RM can be reasonably separated from the foreground one, it is useful not only for the correction of the polarization planes but also by itself, \inred{but it also provides} unique information about the component of the ordered MF along LoS.

\inred{In our case, if the RM pattern within the area of the SNR were associated to internal Faraday rotation, this would impose strong constraints} on the MF configuration in SN~1006.
\inred{Specifically, the fact that the internal RM exhibits the same sign along both bright limbs, while in all other regions it is lower} (Fig.~\ref{fig:figRMinSNR24}) \inredsout{i.e.\ the component of MF along LoS has the same direction in the NE and SW half of the remnant. This means }\inred{would imply} that none of the two simplest models for the morphology of the emission in SN~1006, neither the polar-caps (from uniform ambient MF aligned with the NE-SW direction and electrons accelerated preferentially at the quasi-parallel shock) nor the barrel-like (from uniform ambient MF running from SE to NW with electrons accelerated with the same efficiency at shock of any obliquity), is valid.

Furthermore, from the map of the deviations of the MF from the radial direction (Fig.~\ref{fig:figangdevfromradial}) we can safely say that the existing radio polarization data are consistent with a magnetic pattern more complex than a purely radial MF inside SNR. 
To better understand the MF structure in SN 1006, we propose an ambient field configuration capable of reproducing the observed polarization patterns (Fig.~\ref{fig:3Dmodelfig3DMF}).

A puzzling observational aspect of SN~1006 is the pattern similarity of the maps of the RM, of the deviation from the radial direction, and on the total intensity surface brightness itself, and in particular for their dependence on the azimuthal angle, along the SNR limb.
It should\inred{, however,} be noticed that also the spectral break frequency in X-rays \citep[][their figures~3 and A.1]{2009A&A...501..239M} shows a similar pattern.

A purely ordered MF, even if varying along the LoS inside the evolved SNR, still produces high polarization fractions, at odds with observations. Therefore, we also explored the properties of the disordered component of MF in SN~1006 by comparing the observed values of $\Pi$ with theoretical expectations for anisotropic turbulent MF. 

\inred{In the presence of better and more conclusive radio data, our apporach would} provide useful constraints for developing more refined models of emission of SN~1006, thereby advancing our understanding of MF structure and particle acceleration in young SNRs.

\begin{acknowledgements}
The authors are grateful to E.Reynoso and W. Cotton for sharing the radio observation data on SN~1006 used in this work. 
We acknowledge the support from INAF 2023 RSN4 Theory grant. 
\end{acknowledgements}

\bibliographystyle{aa}
\bibliography{biblio} 

\end{document}